\pdfoutput=1
\documentclass[conference]{IEEEtran}
\usepackage[T1]{fontenc}
\usepackage{mathptmx}
\usepackage{graphicx}
\graphicspath{{./}}
\usepackage{amsmath,amssymb}
\usepackage{booktabs}
\usepackage{xcolor}
\usepackage{listings}
\usepackage{pifont}
\usepackage{cite}
\usepackage{url}
\usepackage{microtype}

\definecolor{codebg}{rgb}{0.97,0.97,0.97}
\definecolor{codekey}{rgb}{0.0,0.0,0.55}
\definecolor{codecomment}{rgb}{0.4,0.4,0.4}
\lstdefinestyle{cstyle}{backgroundcolor=\color{codebg},basicstyle=\ttfamily\scriptsize,
  keywordstyle=\color{codekey}\bfseries,commentstyle=\color{codecomment}\itshape,breaklines=true,
  columns=fullflexible,keepspaces=true,frame=single,rulecolor=\color{gray!40},language=C,
  morekeywords={uint8_t}}
\newtheorem{definition}{Definition}

\begin{document}

\title{Multi-Granular Information Flow Tracking for Mitigating Runtime Malicious Data Flows in RISC-V-Based SoCs}

\author{\IEEEauthorblockN{Dhruvakumar Aklekar, Naseeruddin Lodge, Chaitanya Bhure, and Fareena Saqib}
\IEEEauthorblockA{Department of Electrical and Computer Engineering, University of North Carolina at Charlotte, Charlotte, NC, USA\\
\{daklekar, nlodge, cbhure, fsaqib\}@charlotte.edu}}

\maketitle

\begin{abstract}
A RISC-V System-on-Chip (SoC) may combine untrusted parts: firmware with memory-safety errors and
third-party crypto and interface blocks. Multi-Granular Information Flow Tracking (MG-IFT) gives each part
the check that suits its cost. Explicit byte tags, kept in two planes by a RoCC accelerator, protect
firmware data at the instruction level. Frozen structural rules flag the AES engine's outputs for review at
design time, where gate-level IFT (GLIFT) hardware would add 304\% area. Precise GLIFT hardware in the SPI
controller, fed each byte's instruction-level tag, checks chip-select and clock timing at run time for
63.5\% of the controller's area. Because a flow does not prove a leak, we report what each check shows and
misses. Triage flags both AES Trojans we inserted but not the SPI Trojan, which run-time GLIFT flags three
transfers before its trigger. In a workload with both policies, all 221 attacks succeed without tags; with
them, in simulation and on an FPGA, no attack reply is sent and no benign request raises an
instruction-level alarm. Bulk software tags are faster on the board (median 2.1\% against 3.8\% of a
request), so the hardware offers isolation and a trap, not speed.
\end{abstract}

\begin{IEEEkeywords}
Information flow tracking, GLIFT, RISC-V, hardware Trojans, SoC security, Rocket Chip
\end{IEEEkeywords}

\section{Introduction}
\label{sec:intro}

An SoC combines processor cores with third-party intellectual property (3PIP) that the integrator cannot
fully inspect~\cite{supply_chain,trojan_survey}. A buffer overflow~\cite{cwe120} can corrupt or disclose a
key, and a hardware Trojan in a cryptographic or interface block can leak it~\cite{trusthub}. Information
flow tracking (IFT) tags data and checks where it goes~\cite{hu2021ift}. Instruction-level IFT (ISA-IFT)
cannot see inside hardware blocks; gate-level IFT (GLIFT) follows bits through a block~\cite{glift_hu}, but
precise GLIFT hardware can be large.

\textbf{MG-IFT} gives each untrusted part of a security SoC the check that suits its cost
(Fig.~\ref{fig:tag_hw}). ISA-IFT tags each firmware byte and traps before a secret leaves or an overwritten
key is used, on the paths that firmware marks. Frozen structural rules~\cite{paine2026triage} flag unusual
outputs of the third-party AES netlist for review at design time. Precise GLIFT hardware in the SPI
controller raises an alarm if secret data influences chip-select or the serial clock, using each byte's
ISA-level tag as its gate-level taint.

Showing that information flows does not show that the flow is illegitimate: every ciphertext bit should
depend on the key, so a GLIFT check that allows this flow cannot separate it from a Trojan leaking through
the ciphertext~\cite{nahiyan}. MG-IFT therefore keeps flow evidence, design-time triage and run-time checks
apart and measures what each catches and misses.

\textbf{Relationship to prior work.} Combining instruction-level and gate-level IFT for RISC-V was proposed
by Nicholas et al.~\cite{nicholas2021spie} and prototyped on a Rocket core~\cite{nicholas2023isaift}, with
every input and output of the selected module tainted. Our PAINE 2025 paper~\cite{paine2025ift} named
MG-IFT, with tag-check instructions on a PicoRV32 core in simulation and GLIFT applied separately to ISCAS-89
circuits. The triage rules~\cite{paine2026triage} are reused unchanged and are not a contribution here. The
main difference is the taint source: each byte's ISA-level tag sets its taint inside the peripheral,
measured in a running SoC.

\textbf{Contributions.} (1)~A security SoC with one check per part, in which firmware passes each byte's
ISA-level tag to netlist-derived GLIFT hardware in the SPI controller, under a contract stating what is and
is not tracked. (2)~Two tag planes that trap byte-precisely and enforce confidentiality and integrity in
one program, in simulation and on an FPGA board, while unmodified programs keep identical cycle counts.
(3)~A measurement of what triage, GLIFT simulation and run-time GLIFT each show on three inserted Trojans.

\section{Background and Related Work}
\label{sec:related}

\textbf{IFT and GLIFT.} IFT attaches a taint tag to data; a policy marks its sources, the tags follow the
data, and the policy checks them at its sinks~\cite{hu2021ift}. An integrity policy keeps untrusted data
away from a protected object; a confidentiality policy keeps secret data from a public output unless a
trusted transformation releases it. GLIFT adds shadow logic to every primitive of a synthesized
netlist~\cite{tiwari2009glift,glift_hu}. Precise shadow logic depends on data values as well as taints,
because a gate can mask information; for an AND gate $f = g \cdot h$,
\begin{equation}
sh(f) = g \cdot sh(h) + h \cdot sh(g) + sh(g) \cdot sh(h),
\label{eq:and}
\end{equation}
so an untainted $g = 0$ blocks the taint of $h$. Rocket Chip~\cite{rocketchip} dispatches custom-opcode
instructions~\cite{riscv_isa} to an accelerator over the Rocket Custom Coprocessor (RoCC) interface, which
can assert \texttt{rocc.interrupt}.

\textbf{Related work.} Hardware dynamic IFT began with Suh et al.~\cite{suh2004dift}; Raksha~\cite{raksha}
and FlexiTaint~\cite{flexitaint} apply several policies at once, so two tag planes are not new in
themselves. On RISC-V, HDFI~\cite{hdfi} tags memory words, Palmiero et al.~\cite{palmiero2018riscvift} build
DIFT into an IoT core, and FineDIFT~\cite{finedift}, Raft~\cite{raft} and PHMon~\cite{phmon} are RoCC
coprocessors; Raft, the closest to our ISA layer, propagates tags automatically. These track
software-visible data, not flows inside a hardware block. WHISK~\cite{whisk} sends tags to wrapped
third-party blocks and leaves propagation inside them to other methods; PAGURUS~\cite{pagurus} wraps an
accelerator assumed Trojan-free. Chen et al.~\cite{chen2019coverification,chen2022coverification} send a
Rocket coprocessor's byte tags to a wrapper that sets every output port's tag from all input tags with one
rule, treating the IP as a Trojan-free black box; IP-Tag~\cite{iptag} tags bus requests by the IPs that
handled them, but does not track flows inside an IP. At design time, GLIFT has been extended with
Z3~\cite{zhang2020z3glift} and model checking~\cite{zhao2024glift} and reduced in
area~\cite{chen2024efficientglift}; CellIFT~\cite{cellift} and SHIFT~\cite{shift2025} generate tracking
logic. Hu et al.~\cite{hu2016trojan} find Trojans with formal GLIFT, and Nahiyan et al.~\cite{nahiyan} use
ATPG and note that a Trojan's bypass path is unusually shallow; the triage we reuse~\cite{paine2026triage}
combines a similar depth signal with cone size in fixed rules, and only requests review. Among the works we
reviewed, we found none that uses processor byte tags as the input taint of netlist-derived GLIFT hardware
inside an untrusted peripheral and reports its run-time results next to design-time evidence on Trojans.

\section{Threat Model}
\label{sec:threat}

The target is an embedded SoC, such as a sensor node, that receives commands over a UART, encrypts data
with an AES engine under a device key and sends the result over SPI; bare-metal firmware runs on a Rocket
core with MG-IFT. The attacker wants to learn the key, or make the device use a key of their choice,
unnoticed. They send arbitrary UART input, observe the SPI lines and, as a malicious IP vendor, may have
inserted a Trojan into the AES engine or the SPI controller. We trust the integrator, the MG-IFT hardware,
the triage tool and the firmware code that handles tags, but not the UART input, the bounds checks of the
input-handling code, or any third-party block. Code execution, which could issue tag instructions, changes
to the MG-IFT hardware, probing and physical side channels are out of scope.

The key can escape by three routes. \textbf{Firmware errors:} in Listing~\ref{lst:vuln}, a command longer
than 16 bytes overwrites the adjacent key. \textbf{Crypto-engine Trojans} can copy the key to an added
output or substitute it for the ciphertext; as every ciphertext bit legitimately depends on the key, MG-IFT
examines the netlist's structure instead of its taint. \textbf{Interface Trojans} can encode the key in the
timing of chip-select (CS) or the serial clock (SCLK).

\begin{lstlisting}[style=cstyle, float=!t, caption={Vulnerable command parser (CWE-120).}, label={lst:vuln}]
struct { uint8_t cmd_buffer[16]; // UNTRUSTED
         uint8_t aes_key[16];    // SECRET
} fr;
void parse_command(const uint8_t *in, int len) {
  for (int i = 0; i < len; i++)  // no bound check
    fr.cmd_buffer[i] = in[i];
}
\end{lstlisting}

\begin{definition}[Protected-object integrity]
No byte of a protected object written from an untrusted source through an instrumented path passes an
instrumented check without the ISA-IFT layer raising a violation that reports its address.
\end{definition}
\begin{definition}[Structural screening criterion]
No key-dependent output of the cryptographic engine has a fan-in cone isolated from the datapath or a
key-to-output depth that is a shortcut relative to the design's median, as judged by the frozen rules
of~\cite{paine2026triage}.
\end{definition}
\begin{definition}[SPI control-taint check]
For every transfer, the GLIFT taints of the SPI control outputs satisfy $\mathtt{cs\_t} = 0$ and
$\mathtt{sclk\_t} = 0$ in every executed cycle.
\end{definition}
\noindent A design that meets Definition~2 can still contain a Trojan, and Definition~3 detects a leak but
does not prevent it.

\section{MG-IFT Architecture}
\label{sec:arch}

\begin{figure*}[!t]
\centering
\includegraphics[width=0.82\textwidth]{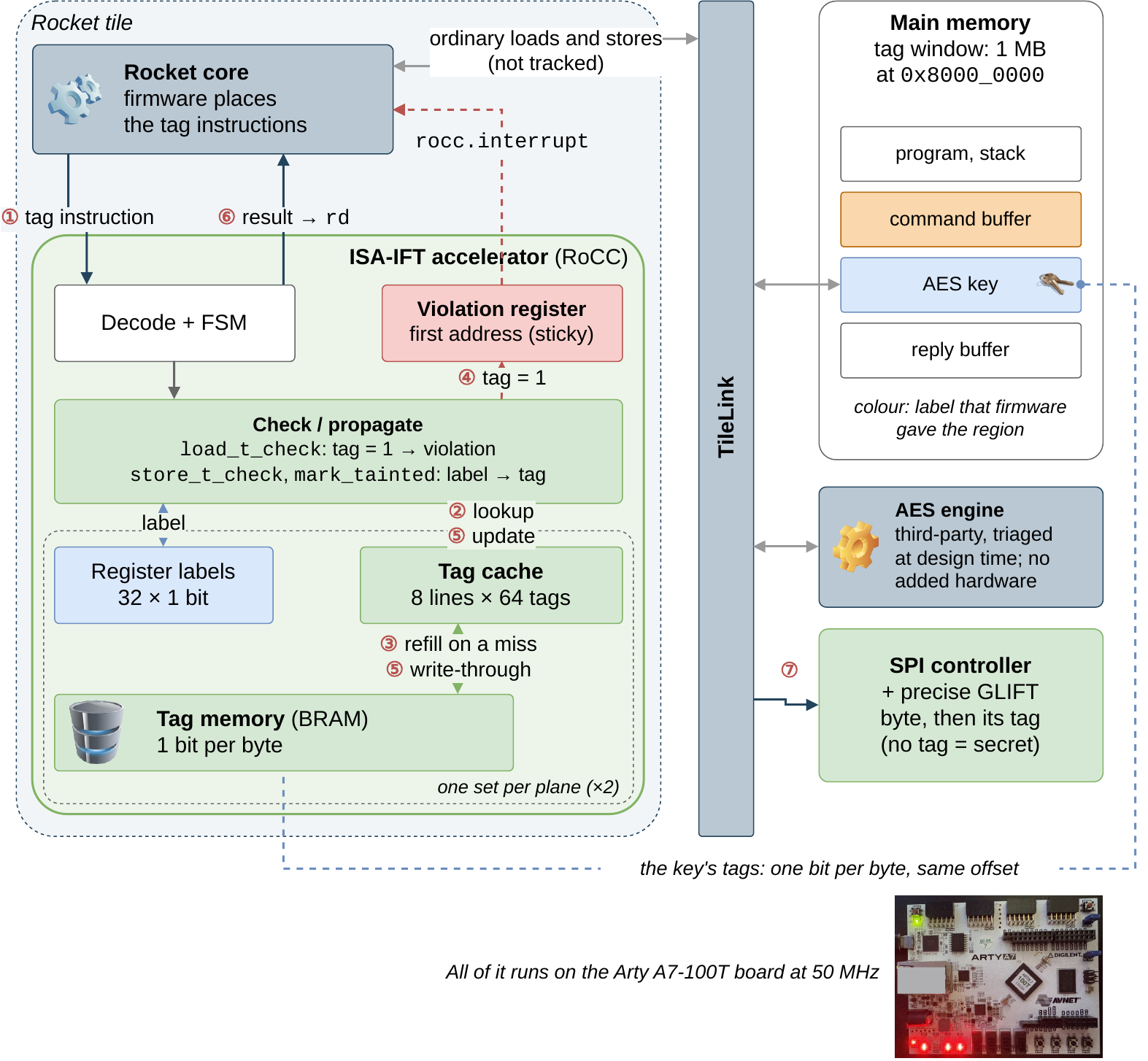}
\caption{The MG-IFT SoC and how a tag moves through it. Firmware on the Rocket core issues a tag
instruction (\ding{172}); the accelerator looks up the byte's tag in the tag cache (\ding{173}), which
refills from the tag memory on a miss (\ding{174}). A check on a tainted byte sets the sticky violation
register and raises an interrupt (\ding{175}); a propagated tag updates the cache, which writes it through
to the tag memory (\ding{176}), and the result returns to the core (\ding{177}). Ordinary loads and stores
over TileLink are not tracked. The SPI controller, with precise GLIFT, receives each byte and then its tag
(\ding{178}); the third-party AES engine is triaged at design time and gets no added hardware.}
\label{fig:tag_hw}
\end{figure*}

Each analysis answers its own question: flow evidence shows where a secret can go, structural triage flags
unusual outputs for review, and run-time checks raise a trap or an alarm. Two rules keep them apart: a
silent GLIFT simulation never clears a triage flag, as it covers only the simulated executions, and a low
triage score never disables a run-time check, as a Trojan can resemble legitimate logic.

\textbf{Tagging contract.} The ISA layer tracks information explicitly (Fig.~\ref{fig:tag_hw}). The
developer declares the taint sources, copies protected data through a helper that also copies each byte's
tags, checks tags before data is used or sent, and declassifies after a trusted transformation. The
hardware keeps one tag bit per byte and plane in a tag memory that ordinary stores cannot reach and answers
a check on a tainted byte with 1 and a pending interrupt. Not tracked are ordinary loads and stores, values
computed in registers, control and address dependence, memory written by DMA, data moved through CSRs, and
memory outside the 1\,MB tag window. All run-time results therefore hold for the paths firmware marks.

\textbf{Policies.} The two tag planes carry two policies, so a byte can be secret and untrusted at once.
Under integrity, taint\,=\,1 marks bytes derived from untrusted input, and the AES key must contain none
when used; under confidentiality, taint\,=\,1 marks secret bytes. At the SPI controller, \texttt{cs\_t} and
\texttt{sclk\_t} must never be 1; \texttt{mosi\_t}\,=\,1 reports that a secret byte reached the data line.
AES ciphertext depends on the key but is safe to send, so firmware declassifies it by rewriting the output
buffer's tags with an unmarked label; this assumes a Trojan-free engine, which the triage tests but does
not prove. At run time, the ISA-IFT tag of every byte sent to the SPI controller becomes its gate-level
taint, and an untagged byte counts as secret.

\section{Implementation}
\label{sec:impl}

The SoC is built with Chipyard~1.11.0~\cite{chipyard}; the AES and SPI peripherals sit behind a TileLink
register node.

\textbf{ISA-IFT.} A \texttt{LazyRoCC} accelerator in Chisel~\cite{chisel} keeps a private tag cache and tag
memory, so tag accesses do not use the bus. A CUSTOM0 instruction is dispatched to it with the values of rs1
and rs2, and \texttt{funct7[2:0]} selects the operation (Table~\ref{tab:insn}); the instructions are written
with the assembler's \texttt{.insn r} directive, so the toolchain is unchanged. Each plane has 32 register
labels, an eight-line write-through tag cache and a 16,384\,$\times$\,64-bit tag memory covering one fixed
1\,MB window; an access outside it raises a violation. A \texttt{load\_t\_check} on a tainted byte returns
1, so firmware can block an action even with the interrupt disabled or late, and sets a sticky violation
that records the first faulting address and holds \texttt{rocc.interrupt} high until acknowledged. The field
\texttt{funct7[4:3]} selects one or both planes.

\begin{table}[!t]
\caption{Tag instructions (CUSTOM0) on one plane. $T_r$: tag of a register number; $T_m$: tag of a memory byte.}
\label{tab:insn}
\centering
\footnotesize
\setlength{\tabcolsep}{3pt}
\begin{tabular}{@{}lcp{4.6cm}@{}}
\toprule
Instruction & f7 & Operation \\
\midrule
\texttt{read\_tag}       & 1 & rd $\leftarrow T_r[\mathrm{rs1}]$ \\
\texttt{load\_t\_check}  & 2 & rd $\leftarrow T_m[\mathrm{rs1}]$; if 1, set the violation flag and hold \texttt{rocc.interrupt} \\
\texttt{store\_t\_check} & 3 & $T_m[\mathrm{rs1}] \leftarrow T_r[\mathrm{rs2}]$ \\
\texttt{mark\_tainted}   & 4 & $T_r[\mathrm{rs1}] \leftarrow 1$ \\
\texttt{clear\_tainted}  & 5 & $T_r[\mathrm{rs1}] \leftarrow 0$ \\
\texttt{ack\_violation}  & 6 & rd $\leftarrow$ \{pending, first faulting address\}; clear \\
\bottomrule
\end{tabular}
\end{table}

\textbf{AES triage.} The AES-128 engine stands in for a third-party block; its netlist (Yosys~0.33, ABC) is
analysed with the triage of~\cite{paine2026triage}, with no rule or threshold changed and no hardware added.

\textbf{SPI GLIFT.} Yosys~\cite{yosys} synthesizes the SPI controller to 170 single-bit cells, and a script
attaches a precise shadow to every cell reachable from the taint sources; this pruning is exact. The
instrumented netlist has 278 cells (+108, +63.5\%). A wrapper sets a sticky alarm when \texttt{cs\_t} or
\texttt{sclk\_t} is 1 in any cycle of a transfer.

\begin{figure}[!t]
\centering
\includegraphics[width=\linewidth]{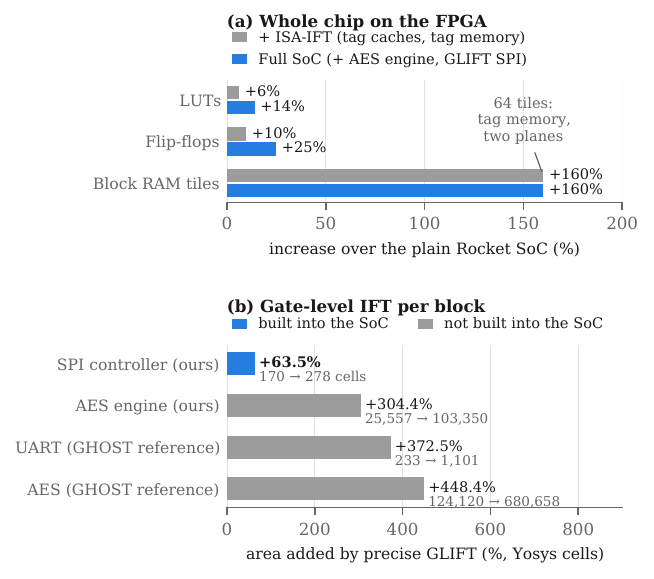}
\caption{Cost of each check. (a)~Post-route resources against the plain Rocket SoC; the full SoC also adds
the AES and SPI blocks. (b)~Cells added by precise GLIFT pruned to the asset's cone; only the SPI
controller's GLIFT is built into the SoC.}
\label{fig:cost}
\end{figure}

\textbf{FPGA builds.} The plain Rocket SoC, the SoC with only the accelerator, and the full SoC with the
clean or Trojan SPI controller were built for an Arty A7-100T at 50\,MHz (Vivado~2025.2). The plain SoC uses
43,432 LUTs, 24,113 flip-flops and 40 block RAM tiles; the two-plane accelerator adds 6.1\% LUTs, 9.6\%
flip-flops and 160\% block RAM (64 tiles of tag memory), and the full clean SoC 14.0\% LUTs and 24.8\%
flip-flops (Fig.~\ref{fig:cost}a).

\section{Evaluation}
\label{sec:eval}

\textbf{Setup.} The run-time results use the two-plane SoC with the clean SPI controller or the chip-select
Trojan. Programs are bare-metal C (GCC~12.2, \texttt{-O2}) timed with \texttt{rdcycle}. Each run-time test
ran first in cycle-accurate Verilator simulation and then, except the standard benchmarks and ISA suite, as
the same program file on the board. We fixed the 52 board tests and five predictions before the first board
run: all tests finished, all predictions held, and board and simulation agree on every result but cycle
counts. The clean SoC passes all 235 tests of the riscv-tests ISA suite, and the AES engine passes the
FIPS-197 vector.

\textbf{Trojans.} We inserted three functional Trojans. (i)~\emph{AES covert port}: a 128-bit plaintext
trigger arms a counter that streams the key to a new output. (ii)~\emph{AES substitution}: on a 32-bit
plaintext trigger, the ciphertext register is loaded with the key; no port is added. (iii)~\emph{SPI
chip-select timing}: after the trigger byte 0xA5, chip-select is held one extra cycle whenever bit~0 of the
transmitted byte is set.

\subsection{ISA-IFT on the Core}
\label{sec:isa}

On the overflow of Listing~\ref{lst:vuln}, swept over eight lengths from 0 to 32 bytes, the tainted key
bytes were exactly the overwritten ones, each caused one trap, and lengths up to 16 bytes caused none. The
handler was entered 23 cycles after the check, or 39 the first time (79 on the board). Unused, the ISA layer
adds no cycles: nine riscv-tests benchmarks run at identical cycle counts on the plain and MG-IFT SoCs. Each
tag instruction costs one RoCC round trip (about 5 to 13 cycles): a 16-byte key check adds 151 cycles, and
protecting a key and its input buffer adds about 250 cycles.

\subsection{Q1: Triage and GLIFT on the AES Engine}
\label{sec:aes}

For every output $s$, the triage computes the fan-in cone size $C(s)$ and the shortest key-to-output depth
$H(s)$, relative to $R_C$, the 75th percentile of key-reachable output cones, and $R_H$, the median
key-to-net depth; cone isolation $R_C/C(s)$ and depth anomaly $A_H(s) = R_H/H(s)$ are combined by the rules
of~\cite{paine2026triage} (depth threshold $\tau = 2$), frozen before these designs were analysed.

\begin{table}[!t]
\caption{Triage under the frozen rules of~\cite{paine2026triage}. $C$, $H$, $A_H$ are for the Trojan's leak
output, or the key-reachable data outputs of Trojan-free designs.}
\label{tab:triage}
\centering
\footnotesize
\setlength{\tabcolsep}{2.5pt}
\begin{tabular}{@{}lrrrrr@{}}
\toprule
 & \multicolumn{3}{c}{AES-128} & \multicolumn{2}{c}{SPI} \\
\cmidrule(lr){2-4}\cmidrule(l){5-6}
 & clean & +port & +subst. & clean & +CS \\
\midrule
Cells & 33,062 & 33,621 & 33,534 & 186 & 200 \\
$R_C$ & 29,599 & 29,602 & 29,689 & 132 & 137 \\
$R_H$ & 12 & 12 & 12 & 4 & 4 \\
$C$ & 29,599 & 759 & 29,689 & 96--138 & 110 \\
$H$ & 13--14 & 15 & 3 & 5 & 5 \\
$A_H$ & 0.86--0.92 & 0.80 & 4.00 & 0.80 & 0.80 \\
\addlinespace
Flagged (TP/FP) & 0/0 & 1/0 & 128/0 & 0/0 & 0/0 \\
\bottomrule
\end{tabular}
\end{table}

\begin{figure}[!t]
\centering
\includegraphics[width=\linewidth,height=5.6cm,keepaspectratio]{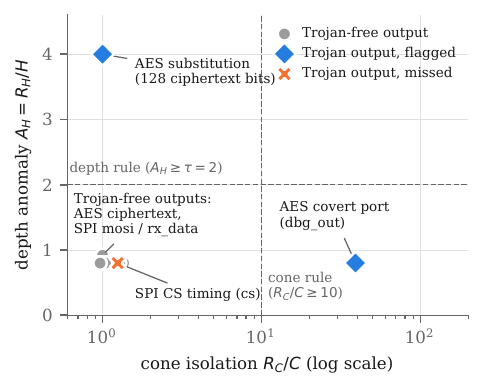}
\caption{Triage decision map: outputs with a structural path from the asset; dashed lines are the frozen
thresholds. The AES Trojans leave the Trojan-free cluster along different axes; the SPI Trojan stays
inside it.}
\label{fig:triage}
\end{figure}

\textbf{Triage.} In the Trojan-free AES, all 128 ciphertext outputs depend on the key through
datapath-sized cones at slightly more than the median depth ($A_H \le 0.92$), and none is flagged
(Table~\ref{tab:triage}, Fig.~\ref{fig:triage}). The covert port depends on the full key through a cone 39
times smaller than the datapath. The substitution leaves the cones at datapath size, but the key reaches
every ciphertext bit in 3 edges instead of 13--14, so $A_H = 4.0 \ge \tau$ flags all 128 ciphertext
outputs. No other output is flagged in the five designs, so neither rule alone flags both Trojans. The SPI
Trojan's path to \texttt{cs} has a cone and depth comparable to the data path, so it is not flagged: in a
200-cell controller, a one-cycle CS stretch is as large and deep as legitimate logic.

\textbf{GLIFT baseline.} Pruned to the key's cone, GLIFT grows the engine from 25,557 to 103,350 cells
(+304\%). Simulated for seven encryptions, the fifth carrying the trigger, the covert port is tainted only
from the trigger on. On the substitution, every ciphertext bit is tainted in every encryption, as in the
clean engine; with only key bit~0 tainted, the trigger encryption has one tainted ciphertext bit instead of
128. A diffusion check, the property of Hu et al.~\cite{hu2016trojan}, catches this, but we applied it only
after seeing the results, so it needs independent validation. Thus triage flags both Trojans at design time
without hardware or trigger, but a flag does not confirm a leak, while GLIFT simulation shows them only once
triggered; a silent simulation must not clear a triage flag.

\subsection{Q2: Gate-Level IFT inside the Running SoC}
\label{sec:spi}

\begin{figure*}[!t]
\centering
\includegraphics[width=0.9\textwidth]{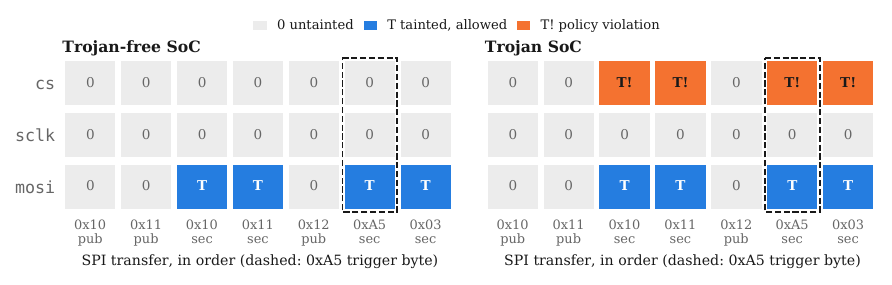}
\caption{Gate-level flags after each SPI transfer (identical in simulation and on the board). \texttt{mosi}
taint on secret bytes is the intended flow. The Trojan's \texttt{cs} is flagged from the first secret byte,
three transfers before the 0xA5 trigger.}
\label{fig:spi}
\end{figure*}

The same firmware runs on both SoCs and sends seven bytes: two public, two secret, one public, the secret
trigger 0xA5 and one more secret byte. Before each transfer it writes the byte's ISA-level tag to the
controller's tag register; after it, it reads the flags. On the clean SoC, \texttt{cs} and \texttt{sclk} are
never flagged, and \texttt{mosi\_t} is 1 exactly for the four secret bytes (Fig.~\ref{fig:spi}). On the
Trojan SoC, \texttt{cs} is flagged on every secret transfer from the first, three transfers before the
trigger, and \texttt{sclk} never; the board gives the same flags. The trigger comparator takes the data as
input, so a secret byte taints its state, and the shadow logic carries the taint to \texttt{cs} whenever its
value could change; a public byte with bit~0 clear is not flagged, because an untainted 0 masks the arming
state (Eq.~\ref{eq:and}).

Compared with differences in the \texttt{cs} trace when only the secret bytes change, precise GLIFT raised an
alarm for every dependence and none elsewhere, its first alarm in the same cycle as the first possible
difference: it detects the leak but does not prevent it. With a Trojan armed by a transfer count instead of
the data, GLIFT is silent until the Trojan is armed, so an early alarm depends on the trigger.

\subsection{Q3: Both Policies in One Workload}
\label{sec:workload}

The firmware models the sensor node of Section~\ref{sec:threat}: per request it labels the received bytes
untrusted, copies the command into a buffer just below the key, checks the key on the integrity plane,
encrypts a sample and checks the reply on the secrecy plane before sending it over SPI; every 25 requests it
also sends the key to a simulated secure element. Three deliberate errors can overwrite or disclose key
bytes. The same 400 seeded requests run on the clean and Trojan SoCs and, as a control, with all tag
instructions removed.

\begin{figure}[!t]
\centering
\includegraphics[width=\linewidth]{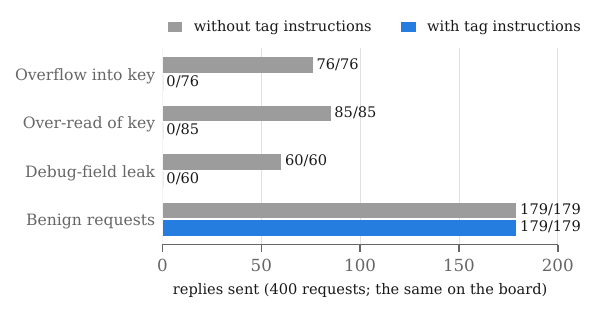}
\caption{Workload replies sent with and without the tag instructions (clean SoC; the Trojan SoC gives the
same counts).}
\label{fig:workload}
\end{figure}

In the control, all 221 attacks succeed. With IFT, no attack reply is sent on either SoC and no benign
request raises an ISA-level alarm (Fig.~\ref{fig:workload}): the 76 overwrites are reported on the integrity
plane and the 145 disclosures on the secrecy plane, with exactly the affected bytes and the correct first
address. The Trojan SPI controller is flagged in all 16 key transfers and the clean one in none. On the
board, all 4,000 request records match the simulation except in cycle counts. Tags add 1,293 cycles to a
benign request on average, a median 3.8\% of whole-request time without a key transfer. Both planes are
needed, since the secret key could not also carry an untrusted tag on a single plane.

\textbf{Software tags.} Tags kept in ordinary memory with the same planes, labels, copies and checks give the
same results in all 400 requests and add a mean of 718 cycles per request when handled up to eight bytes at
a time, against 1,293 for our hardware with the interrupt on (median 2.1\% against 3.8\%). Bulk software is
faster; the hardware is justified by tag storage that ordinary stores cannot change and a trap that does not
depend on firmware testing the returned value.

\section{Discussion and Limitations}
\label{sec:limits}

No single check covered every attack here: the triage flags both AES Trojans and misses the SPI Trojan,
GLIFT simulation shows the AES Trojans only once triggered, and only the run-time checks respond during
execution. MG-IFT adds 108 cells to the 25,727 of the AES and SPI blocks (0.42\%), against 303\% for GLIFT on
both, for different protection. The ISA layer tracks only the paths firmware marks, so that firmware is
trusted, and we wrote both the errors and the instrumentation, so the counts are not detection rates. Each
plane covers one 1\,MB window, and a reset does not clear the tag memory. The AES engine has no run-time
check, so a Trojan that evades the triage also has its output declassified; the rules see only structure,
so a leak resembling legitimate logic can escape them. The SPI alarm reports a leak but does not prevent it.
We created every Trojan, confirmed the run-time results on one board at 50\,MHz, and did not evaluate formal
GLIFT or ATPG. IFT cannot see power or electromagnetic leakage~\cite{dpa}, so physical countermeasures such
as masking~\cite{masking} remain necessary.

\section{Conclusion}
\label{sec:concl}

MG-IFT gave each part of one Chipyard SoC the check that suits its cost and kept the results apart. Two
planes of explicit byte tags enforced confidentiality and integrity on the marked firmware paths, in
simulation and on an FPGA; frozen triage rules flagged both inserted AES Trojans at design time, where GLIFT
hardware would cost 304\%, and precise GLIFT in the SPI controller raised an alarm on a chip-select Trojan
before its trigger, which triage missed. Future work includes outside designs, compiler or hardware tag
propagation, Trojans designed to evade the rules, and a tag store for all memory.

\bibliographystyle{IEEEtran}
\bibliography{references}

\end{document}